\documentclass[aps,pre,reprint,floatfix,nofootinbib]{revtex4-2}

\usepackage{bm}
\usepackage{graphicx}
\usepackage{amsmath, amsthm, amssymb}
\usepackage{theorem}
\usepackage{ascmac}
\usepackage{mathrsfs}
\usepackage{xspace}
\usepackage{placeins}
\usepackage{float}

\newcommand{\singlefiguresize}{0.85\columnwidth}

\newcommand{\VEC}[1]{\overrightarrow{#1}}

\newcommand{\iu}{\mathit{i}}

\newcommand{\nmol}{n_{\mathrm{mol}}}
\newcommand{\nres}{n_{\mathrm{res}}}
\newcommand{\nsys}{n_{\mathrm{sys}}}
\newcommand{\nsol}{n_{\mathrm{sol}}}
\begin{document}

\title{Kinetic-energy distributions of a bead--spring molecule in quasi-equilibrium and dynamically induced conformations}
\author{Tatsuo Yanagita}
\affiliation{Department of Engineering Science, Osaka Electro-Communication University, Neyagawa 572-8530, Japan}
\email{Contact author: yanagita@osakac.ac.jp}

\author{Tetsuro Konishi}
\affiliation{General Education Division, College of Engineering, Chubu University, Kasugai 487-8501, Japan}
\email{tkonishi@fsc.chubu.ac.jp}

\begin{abstract}
We investigate the kinetic-energy distributions of a free-end bead--spring
molecule consisting of $N_b$ beads and immersed in a two-dimensional
solvent.  The complete molecule--solvent system evolves under isolated
Hamiltonian dynamics, while the solvent acts as a finite thermal bath for
the molecular subsystem.  The results are classified into (A) a
flexible-chain regime and (B) a stiff-chain regime, with the latter further
divided according to whether the lowest longitudinal normal mode (mode 1) is
selectively excited.

(A) For flexible chains, the single-particle solvent energy follows the
two-dimensional Maxwell--Boltzmann exponential distribution, and the total
molecular kinetic-energy distribution is qualitatively consistent with the
equilibrium reference based on the theoretical molecular degrees of freedom
$n_{\mathrm{mol}}^{\mathrm{eq}}=2N_b$.  The observed effective degrees of
freedom are shifted by the finite size of the solvent bath and approach the
corresponding canonical value as the number of solvent particles increases.

(B) For stiff chains, two distinct states arise depending on the
initial condition.  (B1) When no internal normal mode is selectively excited,
stiff chains form a quasi-equilibrium (QE) state.  The high-frequency stretching
modes exchange energy only weakly with the remaining degrees of freedom.
Consequently, the molecular kinetic-energy distribution retains a
Maxwell--Boltzmann form but broadens because suppressed energy exchange
reduces the active molecular kinetic degrees of freedom toward the
theoretical value $n_{\mathrm{mol}}^{\mathrm{QE}}=N_b+1$.
(B2) When a straight molecule initially at rest is displaced along
mode 1, its deformation energy is concentrated in this mode.  Strong
time-scale separation suppresses the transfer of this energy to the other
molecular modes and the solvent, thereby stabilizing the straight
conformation.  The resulting stabilized state is referred to as a
dynamically induced conformation (DIC).    The kinetic-energy distribution
of the solvent particles remains close to a thermal exponential form,
whereas the molecular kinetic energy is not described by a
single canonical law.  Its distribution is qualitatively captured by a
convolution of a coherent arcsine density and a thermal canonical density.

\end{abstract}
\date{\today }

\maketitle
\section{Introduction}
\label{sec:intro}

The redistribution of energy among dynamical degrees of freedom (DOFs) is a
fundamental problem in nonequilibrium statistical mechanics.  In an isolated
Hamiltonian system, equipartition may be approached only after a relaxation
time that is much longer than the characteristic microscopic time scale.
A classical example is the Fermi--Pasta--Ulam--Tsingou system, in which weak
nonlinearity and near-integrability produce slow and multistage relaxation
\cite{FPU1965,PhysRevA.31.1039,campbell-fpu-fifty-years-2005,
gallavotti-fpu-status-2008,PhysRevE.92.022917}.  Long-lived
macroscopically quasistationary states also occur in the one-dimensional
self-gravitating sheet model
\cite{hohl-feix-1967,yamashiro-core-halo-1992,
sheet-tkg-1,sheet-tgk-2,sheet-tgk-3}.  Although the microscopic
mechanisms differ among these systems, they share the general feature that
energy exchange can remain incomplete over physically relevant observation
times.

A particularly transparent origin of slow relaxation is a large separation
between the intrinsic time scales of coupled subsystems.  When fast
oscillations interact only weakly with slow DOFs, the exchange
of energy between them can become extremely inefficient.  This mechanism
was recognized in the early work of Boltzmann and Jeans
\cite{boltzmann-1895,Jeans-1903,Jeans-1905} and was subsequently formulated
in terms of Boltzmann--Jeans and Landau--Teller-type estimates
\cite{landau-teller-1936,rapp-vibrational-exchange-1960,jeans-93}.  Numerical and perturbative studies have demonstrated the
associated freezing of high-frequency DOFs in classical
Hamiltonian systems
\cite{benettin-jeans-2,jeans-numeric-91,
benettin-jeans-ptp-94,benettin-jeans-nonlin-96}.
Related restrictions on vibrational-energy transport are also relevant to
nonequilibrium molecular and protein dynamics
\cite{doi:10.1021/acs.jpclett.5b02514}.

A bead--spring molecule is a coarse-grained model in which particles
representing molecular units are connected by elastic springs.  When immersed
in a solvent, it provides a minimal Hamiltonian model in which this slow--fast
energy exchange can be examined directly.  Such models are widely used as
coarse-grained descriptions of polymeric molecules \cite{doi-edwards}.
In the present setting, collisions
with solvent particles couple the translational motion of the solvent to the
internal motion of the chain.  For soft springs, these interactions lead to
ordinary thermalization.  For stiff springs, however, the high-frequency
stretching modes exchange energy only slowly with the remaining molecular
and solvent DOFs.

\begin{figure*}[!t]
\centering
\includegraphics[width=0.98\textwidth]{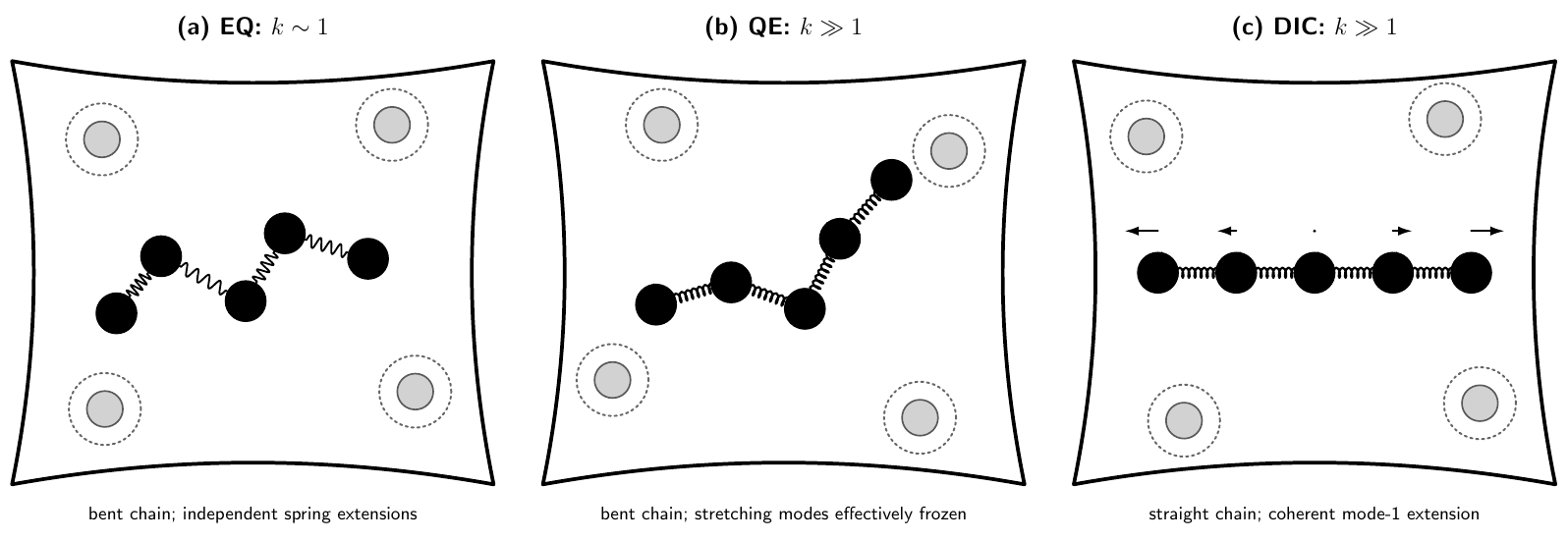}
\caption{
Schematics of the bead--spring molecule and solvent in the three
regimes.  Black circles and coils denote the molecular beads and springs;
gray circles denote solvent particles, and the dotted circles indicate their
isotropic interaction ranges.  (a) In equilibrium (EQ) for a flexible chain,
$k\sim1$, the molecule is bent and the four spring extensions fluctuate
independently.  (b) In the QE state for a stiff chain, $k\gg1$, without
selective mode excitation, the stretching motions are effectively frozen on
the observation time scale, while bending remains active.  (c) In the DIC state for $k\gg1$, mode 1 is selectively excited.
The arrows show one phase of the coherent longitudinal motion
that stabilizes the straight configuration.}
\label{fig:model1}
\end{figure*}

In our previous studies of serially connected bead--spring molecules, we
showed that a large separation between the vibrational and collisional time
scales produces slow relaxation and a long-lived quasi-equilibrium (QE) state
\cite{konishi-yanagita-chain,konishi-yanagita-solvent}.  This QE energy
partition is related to that at thermal equilibrium in the corresponding
holonomically constrained chain, where the stiff springs are replaced by
rigid links and generalized equipartition permits nonuniform bead kinetic
energies \cite{chain-letter-JSTAT-2009,konishi-yanagita-holonomic-2023}.
Here, the term
QE state refers to a macroscopically quasistationary regime
that persists for a time much longer than the microscopic dynamical time
scale because relaxation toward full thermal equilibrium is strongly
suppressed.  It is not a true equilibrium state: energy exchange among the
relevant DOFs remains incomplete and proceeds only slowly.
In particular, Ref.~\cite{yanagita-konishi-pre-2021} investigated the
emergence of the QE state and
the associated mean energies of the molecule and solvent.  That
work compared the time-averaged kinetic energies of molecular beads and
solvent particles, examined their dependence on molecular topology,
the number $N_b$ of molecular beads, and the number $N_s$ of solvent
particles, and explained the unequal energy partition by applying
equipartition arguments to the active harmonic DOFs.  Thus, the previous
work concerned primarily the allocation of mean energy between the molecule
and the solvent.

A distinct nonequilibrium regime arises when a normal mode of a
stiff molecule is selectively excited.  Fast internal oscillations can then
generate an effective potential that stabilizes a molecular conformation;
this phenomenon is referred to as a dynamically induced conformation (DIC)
\cite{yamaguchi-dic-2022,yamaguchi-dic-manybody-2023}.  In the present study,
we consider a straight molecule whose beads are initially at rest and whose
deformation energy is concentrated in the lowest longitudinal normal mode,
hereafter called mode 1.  For sufficiently stiff springs, the strong
separation between the vibrational and collisional time scales suppresses
energy transfer from mode 1 to the other molecular modes and the solvent.
The resulting persistence of the 
energy of mode 1 dynamically stabilizes the
straight conformation.  This state differs from the QE state, in which no
internal mode is selectively excited and the molecular kinetic energy is
described by a thermal distribution with reduced active degrees of freedom.

Figure~\ref{fig:model1} schematically summarizes the equilibrium, QE, and DIC
regimes considered below.

The present work extends the earlier studies of QE energy allocation
and dynamically induced conformations by examining kinetic-energy
distributions beyond their time-averaged values.  Specifically, we analyze
the kinetic-energy distributions of individual solvent particles and of the
molecule as a whole,
using canonical-limit and finite-bath descriptions of the effective degrees
of freedom.  These distributions allow us to determine whether the solvent
retains a Maxwell--Boltzmann form while the stiff molecule behaves as a
subsystem with a reduced number of active kinetic DOFs.  For the DIC state
considered here, we also quantify the persistence of the
 energy of mode 1 and
the stabilization of the straight conformation through the lowest-mode energy
and the normalized end-to-end distance.  The molecular kinetic-energy
distribution is then described by a convolution of the thermal background and
a coherent contribution from the fast internal oscillation.

Section~\ref{sec:model} describes the bead--spring molecule--solvent model,
Sec.~\ref{sec:reference-distributions} develops the canonical and finite-bath
reference distributions, and Sec.~\ref{sec:numerical-methods} gives the
numerical methods and initial conditions.  Section~\ref{sec:numerics}
presents the equilibrium and QE results and then the DIC results, and
Sec.~\ref{sec:summary} summarizes the conclusions.
\section{Model: The bead--spring molecule in solvent}
\label{sec:model}

The bead--spring molecule considered here is a free-end chain of masses
connected serially by linear springs.  The molecule is confined by an external
potential and interacts with solvent particles.  Although the individual
springs are linear in their extension, the interaction and confinement terms
make the complete two-dimensional dynamics nonlinear.

The system consists of a molecule containing $N_b$ beads and a solvent
containing $N_s$ particles.  As in Ref.~\cite{yanagita-konishi-pre-2021},
all particles have the common mass $m$ in the simulations reported below.
The Hamiltonian is
\begin{align}
H &= H_{\rm mol} + H_{\rm sol} + H_{\rm int},
\label{eq:hamiltonian-all}\\
H_{\rm mol}
&= \sum_{i=1}^{N_b}\frac{|\VEC{p}_i|^2}{2m}
+\frac{k}{2}\sum_{i=1}^{N_b-1}
 \left(\left|\VEC{r}_{i+1}-\VEC{r}_i\right|-\ell\right)^2
 \nonumber\\
&\quad +\sum_{i=1}^{N_b}U_{\rm ext}(\VEC{r}_i),
\label{eq:hamiltonian-chain}\\
H_{\rm sol}
&= \sum_{\alpha=1}^{N_s}\frac{|\VEC{p}_\alpha|^2}{2m}
+\sum_{\alpha=1}^{N_s}U_{\rm ext}(\VEC{r}_\alpha),
\label{eq:hamiltonian-solvent}\\
H_{\rm int}
&= \sum_{i=1}^{N_b}\sum_{\alpha=1}^{N_s}
 U_{cs}\left(\left|\VEC{r}_i-\VEC{r}_\alpha\right|\right)
 \nonumber\\
&\quad +\sum_{1\leq\alpha<\beta\leq N_s}
 U_{ss}\left(\left|\VEC{r}_\alpha-\VEC{r}_\beta\right|\right).
\label{eq:hamiltonian-interaction}
\end{align}
Here $i$ labels a molecular bead, while $\alpha$ and $\beta$ label solvent particles;
$\VEC{r}$ and $\VEC{p}$ denote their positions and conjugate momenta.  The
molecular chain contains only the $N_b-1$ nearest-neighbor springs displayed
explicitly in Eq.~(\ref{eq:hamiltonian-chain}), corresponding to free-end
boundary conditions.  Their common stiffness and natural length are $k$ and
$\ell$, respectively, where $k$ is the intramolecular spring
constant.

The molecule--solvent and solvent--solvent interactions have the common
short-range repulsive form
\begin{equation}
 U_{\mu\nu}(r)=
 \begin{cases}
 \displaystyle \frac{k_{\mu\nu}}{2}(r-\ell_{\mu\nu})^2,
   & r<\ell_{\mu\nu},\\[3pt]
 0, & r\geq \ell_{\mu\nu},
 \end{cases}
 \qquad (\mu\nu=cs,ss),
 \label{eq:potential-int}
\end{equation}
Here $r$ is the distance between the two interacting particles.
The cutoff distances are $\ell_{cs}=r_c+r_s$ and $\ell_{ss}=2r_s$,
where $r_c$ and $r_s$ are the interaction-range parameters associated
with a molecular bead and a solvent particle, respectively.
The corresponding contact stiffnesses are $k_{cs}$ and $k_{ss}$.

The external potential confines the molecule and solvent to a finite region:
\begin{equation}
 U_{\rm ext}(\VEC{r})
 =a\sum_{n=1}^{N_{\rm wall}}
 \left[
   \left|\VEC{r}-\VEC{R}_n\right|^2-R_{\rm wall}^2
 \right]^{-3}.
 \label{eq:potential-external}
\end{equation}
Here $N_{\rm wall}=4$ and $a=E_{\rm w}/6$.  The four wall centers are
\begin{align}
 \VEC{R}_1&=(R,0), & \VEC{R}_2&=(0,R),\nonumber\\
 \VEC{R}_3&=(-R,0), & \VEC{R}_4&=(0,-R),
\end{align}
with
\begin{equation}
 R_{\rm wall}=4L_{\rm wall},\qquad
 R=L_{\rm wall}+\sqrt{R_{\rm wall}^2-L_{\rm wall}^2}.
\end{equation}
Hence, the total energy is the only conserved quantity of
the system.

\section{Canonical and finite-bath reference distributions}
\label{sec:reference-distributions}

We distinguish particle numbers from numbers of active quadratic
degrees of freedom.  Here, $N_b$ and $N_s$ denote the numbers of molecular
beads and solvent particles, respectively, whereas $\nmol$, $\nres$, and
$\nsys$ denote the numbers of active molecular kinetic, complementary
reservoir, and total quadratic DOFs, respectively, with
$\nsys=\nmol+\nres$.  In particular, $\nmol$ need not equal $N_b$; for a
flexible molecule with all two-dimensional Cartesian kinetic coordinates
active, $\nmol=2N_b$.

To make the kinetic variables explicit, let $p_a$ and $m_a$ denote the
momentum component and its associated mass for the $a$-th quadratic kinetic
DOF, and define
\begin{equation}
 z_a=\frac{p_a}{\sqrt{m_a}}.
 \label{eq:mass-normalized-momentum}
\end{equation}
For the canonical derivation below, let $\nmol$ denote the number
of active quadratic kinetic terms associated with the molecule.  The total
molecular kinetic energy is then
\begin{equation}
 K=\sum_{a=1}^{\nmol}\frac{p_a^2}{2m_a}
  =\frac{1}{2}\sum_{a=1}^{\nmol}z_a^2.
 \label{eq:normalized-kinetic-energy}
\end{equation}
For the bead--spring molecule, $m_a=m$, with
$z_{2i-1}=p_x^i/\sqrt{m}$ and $z_{2i}=p_y^i/\sqrt{m}$.

Under the canonical distribution at inverse temperature
$\beta=(k_BT)^{-1}$, the normalized momenta have the joint probability
density
\begin{equation}
 \rho_{\nmol}(\boldsymbol{z})=
 \frac{1}{Z_p(\beta)}
 \exp\left[-\frac{\beta}{2}\sum_{a=1}^{\nmol}z_a^2\right],
 \label{eq:canonical-momentum-density}
\end{equation}
where the momentum partition function is
\begin{equation}
 \begin{aligned}
 Z_p(\beta)
 &=\int_{\mathbb{R}^{\nmol}}
 \exp\left[-\frac{\beta}{2}\sum_{a=1}^{\nmol}z_a^2\right]
 d^{\nmol}z\\
 &=\left(\frac{2\pi}{\beta}\right)^{\nmol/2}.
 \end{aligned}
 \label{eq:momentum-partition-function}
\end{equation}
Integrating Eq.~(\ref{eq:canonical-momentum-density}) over the angular
variables in the $\nmol$-dimensional momentum space gives the canonical
distribution of the total kinetic energy,
\begin{equation}
 P_{\nmol}(K)=\frac{1}{Z_{\nmol}^{(K)}(\beta)}
 K^{\nmol/2-1}e^{-\beta K},\qquad K\geq0,
 \label{eq:mb-energy-general}
\end{equation}
where
\begin{equation}
 \begin{aligned}
 Z_{\nmol}^{(K)}(\beta)
 &=\int_0^\infty K^{\nmol/2-1}e^{-\beta K}\,dK\\
 &=\beta^{-\nmol/2}Z_{\nmol}^{(K)}(1)
 \end{aligned}
 \label{eq:kinetic-energy-partition-function}
\end{equation}
is the corresponding kinetic-energy partition function; the second equality
follows from the change of variable $u=\beta K$.  The factor
$K^{\nmol/2-1}$
results from the radial volume element of the momentum space, whereas
$e^{-\beta K}$ is the Boltzmann factor.  The first two moments
follow directly from derivatives of the partition function:
\begin{equation}
 \begin{aligned}
 \langle K\rangle
 &=-\frac{\partial\ln Z_{\nmol}^{(K)}}{\partial\beta}
 =\frac{\nmol}{2\beta},\\
 \operatorname{Var}(K)
 &=\frac{\partial^2\ln Z_{\nmol}^{(K)}}{\partial\beta^2}
 =\frac{\nmol}{2\beta^2}.
 \end{aligned}
 \label{eq:canonical-kinetic-moments}
\end{equation}
Here $\langle\cdot\rangle$ denotes a canonical-ensemble average, and
$\operatorname{Var}(K)\equiv\langle K^2\rangle-\langle K\rangle^2$.
Eliminating the unknown inverse temperature gives
\begin{equation}
 \frac{2\langle K\rangle^2}{\operatorname{Var}(K)}=\nmol.
 \label{eq:canonical-moment-degree-count}
\end{equation}
This relation motivates the moment-based definition of the observed effective
DOFs used in Sec.~\ref{subsec:free-end-numerical-check}.

The system evolves at fixed total energy, while the
molecule is treated as a subsystem coupled to the solvent.  Equation~
(\ref{eq:mb-energy-general}) is used as the canonical-limit reference
distribution of this subsystem.
More generally, a finite-bath reference can be obtained by considering the
subsystem energy at fixed total available energy.    Using the notation introduced above, the finite-bath
construction treats $\nres$ as the active complement of the molecular
kinetic subsystem.  These quantities
are the active harmonic DOFs corresponding to those introduced in
Ref.~\cite{yanagita-konishi-pre-2021}.  If the
remaining DOFs are approximated by a quadratic reservoir, the marginal
distribution is
\begin{equation}
 \begin{aligned}
 P_{\mathrm{fb}}(K\mid E)
 &=\frac{K^{\nmol/2-1}
 (E-K)^{\nres/2-1}}
 {Z_{\mathrm{fb}}(E)},\\
 &\hspace{3.5em}0\leq K\leq E,
 \end{aligned}
 \label{eq:finite-bath-energy}
\end{equation}
where
\begin{equation}
 Z_{\mathrm{fb}}(E)=
 \int_0^E K^{\nmol/2-1}
 (E-K)^{\nres/2-1}\,dK
 \label{eq:finite-bath-partition-function}
\end{equation}
is the corresponding finite-bath normalization integral.  When the bath is
much larger than the subsystem and $K\ll E$, the factor
$(E-K)^{\nres/2-1}$ approaches an
exponential, and Eq.~(\ref{eq:finite-bath-energy}) reduces to the canonical
kinetic-energy distribution in Eq.~(\ref{eq:mb-energy-general}).

The first two moments of the finite-bath distribution are
\begin{equation}
 \langle K\rangle=E\frac{\nmol}{\nsys},\qquad
 \operatorname{Var}(K)
 =E^2\frac{2\nmol\nres}
 {\nsys^2(\nsys+2)}.
 \label{eq:finite-bath-moments}
\end{equation}
Consequently, applying the canonical moment relation to this distribution
gives
\begin{equation}
 \begin{aligned}
 n_{\mathrm{eff}}^{(\mathrm{fb})}
 &=\frac{2\langle K\rangle^2}{\operatorname{Var}(K)}
 =\frac{\nmol(\nsys+2)}{\nres}\\
 &=\nmol\left(1+
 \frac{\nmol+2}{\nres}\right).
 \end{aligned}
 \label{eq:finite-bath-neff}
\end{equation}
Thus a finite microcanonical bath makes the subsystem distribution narrower
than the corresponding canonical kinetic-energy distribution and shifts the moment
estimate above the theoretical canonical molecular DOFs
$\nmol$.  Since the collision and
spring potentials are not purely quadratic, this construction is used as a
finite-size estimate rather than as an exact microcanonical prediction.

\section{Numerical methods}
\label{sec:numerical-methods}

The equations of motion were integrated using the fixed-step, second-order
implicit trapezoidal rule.  For the stiffness-dependence simulations,
the time step was set to $\Delta t=10^{-2}/\sqrt{k}$.  The Hamiltonian drift
was monitored throughout and remained small enough not to affect the
qualitative distribution comparisons.
At each sampled time, the total molecular and solvent kinetic energies and
their corresponding per-particle averages are
\begin{align}
 K_{\mathrm{mol}}^{\mathrm{tot}}&=\sum_{i=1}^{N_b}
 \frac{(p_x^i)^2+(p_y^i)^2}{2m},\nonumber\\
 K_{\mathrm{sol}}^{\mathrm{tot}}&=\sum_{\alpha=1}^{N_s}
 \frac{(p_x^\alpha)^2+(p_y^\alpha)^2}{2m},\nonumber\\
 \overline{K}_{\mathrm{mol}}&=
 \frac{K_{\mathrm{mol}}^{\mathrm{tot}}}{N_b},\qquad
 \overline{K}_{\mathrm{sol}}=
 \frac{K_{\mathrm{sol}}^{\mathrm{tot}}}{N_s}.
 \label{eq:free-end-molecular-kinetic-energy}
\end{align}
Here an overbar denotes a particle average.

The molecular initial conditions are specified as follows.
For a straight chain oriented at an angle $\phi$ to the $x$ axis, the
zero-stretching-energy initial positions are
\begin{equation}
 \VEC{r}_i(0)
 =\left(i-\frac{N_b+1}{2}\right)\ell
 (\cos\phi,\sin\phi),
 \qquad i=1,\ldots,N_b.
 \label{eq:initial-position-chain}
\end{equation}
This configuration places the center of mass at the origin and makes every
initial bond length exactly $\ell$.  
The straight diagonal configuration $\phi=\pi/4$ is used as the initial molecular configuration in the equilibrium and QE simulations.  Therefore,
\begin{equation}
 x_i(0)=y_i(0)
 =\left(i-\frac{N_b+1}{2}\right)\frac{\ell}{\sqrt{2}},
 \qquad i=1,\ldots,N_b.
 \label{eq:initial-position-diagonal}
\end{equation}

For all DIC simulations, the diagonal reference chain is displaced along
its lowest longitudinal normal mode.

Every molecular bead starts at rest:
\begin{equation}
 \dot{\VEC{r}}_i(0)=\VEC{0}\quad(i=1,\ldots,N_b),
 \qquad K_{\mathrm{mol}}^{\mathrm{ini,tot}}=0.
 \label{eq:dic-initial-rest}
\end{equation}

To form the ensemble, each trajectory is initialized independently
with randomized solvent positions and velocity directions, as described
below.
The solvent particles are placed randomly subject to the condition that the
solvent--solvent pair interaction vanishes initially.  The solvent initial
condition is specified by its total kinetic energy
$K_{\mathrm{sol}}^{\mathrm{ini,tot}}$.  
The initial solvent momenta are assigned as
\begin{equation}
\begin{aligned}
 \VEC{p}_{\alpha}(0)
 =
 \sqrt{\frac{2mK_{\mathrm{sol}}^{\mathrm{ini,tot}}}{N_s}}
 \left(
   \cos\theta_{\alpha},
   \sin\theta_{\alpha}
 \right),
 \\[2pt]
 \theta_{\alpha}\sim \mathcal{U}(0,2\pi),
\end{aligned}
 \label{eq:initial-solvent-momenta}
\end{equation}
where $\mathcal{U}(a,b)$ denotes the continuous uniform distribution on
$[a,b)$.  It then follows that
\begin{equation}
 \sum_{\alpha=1}^{N_s}
 \frac{\left|\VEC{p}_{\alpha}(0)\right|^2}{2m}
 =
 K_{\mathrm{sol}}^{\mathrm{ini,tot}}.
 \label{eq:initial-solvent-energy}
\end{equation}
Unless otherwise stated, we use reduced units with
$m=\ell=k_B=1$, and set $r_c=r_s=0.35$, $L_{\rm wall}=4.5$,
$E_{\rm w}=0.1$, and $k_{cs}=k_{ss}=1$.  We vary the intramolecular spring
constant $k$.  Since the characteristic stretching frequency scales as
$\omega_{\rm str}\sim\sqrt{k/m}$, $k=1$ represents the flexible-chain regime,
whereas $k\gg1$ produces a strong separation between the stretching and
collisional time scales.
We denote the initial
total energy by $E_0$.  
\section{Numerical results}
\label{sec:numerics}

\begin{figure*}[!t]
\begin{center}
\includegraphics[width=0.90\textwidth]{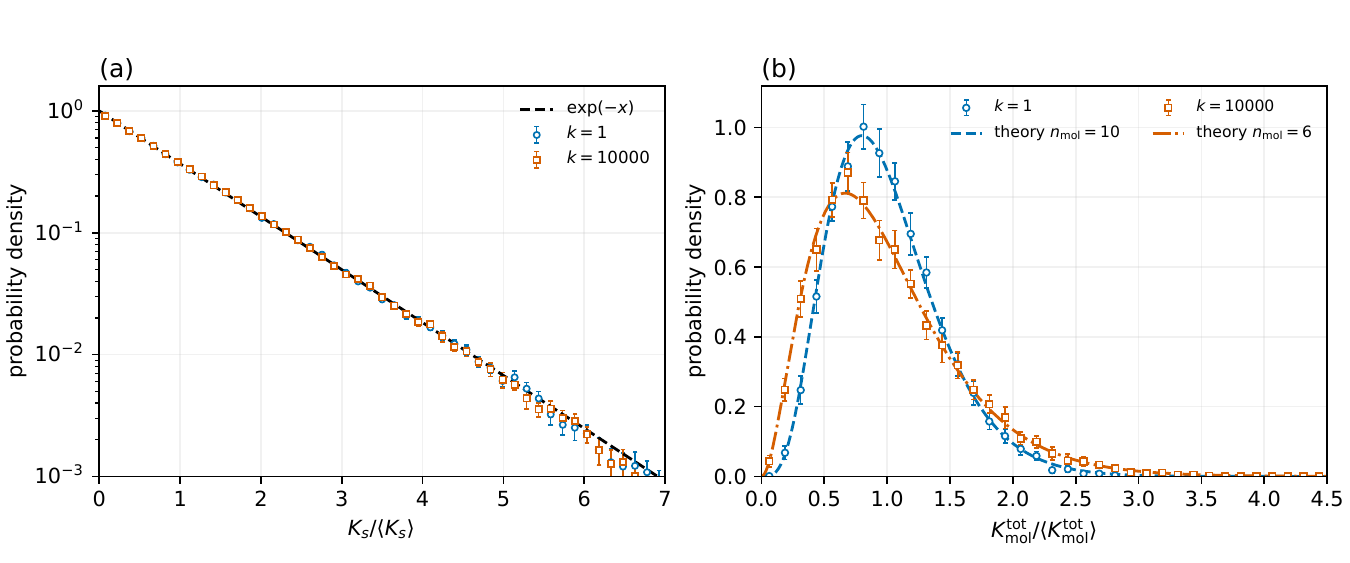}
\end{center}
\caption{Normalized kinetic-energy distributions for $N_b=5$.
(a) Probability density of the normalized solvent kinetic energy
$x=K_s/\langle K_s\rangle$, where $K_s$ is the kinetic energy of a
single solvent particle. The vertical scale is logarithmic, and the
black dashed line is $e^{-x}$.  (b) Total molecular kinetic
energy.  The blue dashed and orange dash-dotted curves are the
Maxwell--Boltzmann predictions for $\nmol=10$ and $6$,
respectively.  The former corresponds to the flexible chain,
whereas the latter corresponds to the stiff QE chain.
Open circles and squares show the corresponding simulations; bars are 95\%
CIs.  Data are averaged over $M=20$ independent trajectories retained over
$1000\leq t\leq5000$ and sampled every 10 time units.}
\label{fig:free-nc5-kc-comparison}
\end{figure*}

We examine three physical regimes: (A) equilibrium in a flexible
chain; (B1) a quasi-equilibrium (QE) state in a stiff chain without selective
excitation of an internal vibrational mode; and (B2) a dynamically induced
conformation (DIC) produced in a stiff chain by initially assigning
deformation energy to the lowest longitudinal mode (mode 1).  We first
compare the molecular and solvent kinetic-energy
distributions in regimes (A) and (B1), and then analyze the energy transfer,
structural response, and kinetic-energy distribution in regime (B2).

The measured molecular-subsystem distributions are compared with
canonical-limit and finite-bath reference distributions as described in
Sec.~\ref{sec:reference-distributions}.
Below, the superscripts ``eq'', ``QE'' and ``DIC'' label the equilibrium, 
quasi-equilibrium and DIC predictions, respectively.

\subsection{Equilibrium and QE distributions}
\label{subsec:free-end-numerical-check}

This subsection treats the first two regimes, (A) equilibrium and
(B1) QE, together because their kinetic-energy distributions are compared
directly.

For the equilibrium and QE distributions and the chain-length dependence,
the molecule starts with zero kinetic and spring energy, and the
initial solvent kinetic energy is
$K_{\mathrm{sol}}^{\mathrm{ini,tot}}=0.1$.


Figure~\ref{fig:free-nc5-kc-comparison} compares the distribution shapes for
$N_b=5$ using the dimensionless energy $x=K/\langle K\rangle$, where the mean
is evaluated separately for each observable and trajectory.  In panel (a),
the normalized solvent distributions are close to the exponential
$e^{-x}$ for both $k=1$ and $10000$.  In panel (b), the normalized total
molecular kinetic-energy distribution for $k=1$ is consistent with
the Maxwell--Boltzmann distribution for $\nmol=10$.  In contrast,
the $k=10000$ distribution is consistent with the reduced value
$\nmol=6$ and is visibly broader than the $\nmol=10$
prediction.  This difference reflects the effective freezing of the
$N_b-1$ stretching motions.  For $N_b=5$, this reduction gives
$n_{\mathrm{mol}}^{\mathrm{QE}}=2N_b-(N_b-1)=10-4=6$; the four subtracted
stretching motions correspond to the four springs shown in
Fig.~\ref{fig:model1}.

For a fully equilibrated flexible chain, the total kinetic energy is
$K_{\mathrm{mol}}^{\mathrm{tot}}=\sum_i[(p_x^i)^2+(p_y^i)^2]/(2m)$, and its DOF is
$n_{\mathrm{mol}}^{\mathrm{eq}}=2N_b$.  
In a QE state for $k \gg 1$, however, the $N_b-1$ stretching motions are effectively frozen, the
QE reference value is reduced to
$n_{\mathrm{mol}}^{\mathrm{QE}}=2N_b-(N_b-1)=N_b+1$.  
The reference curves in Fig.~\ref{fig:free-nc5-kc-comparison}(b) are the
corresponding Maxwell--Boltzmann distributions in
Eq.~(\ref{eq:mb-energy-general}).

\begin{figure}[!t]
\begin{center}
\includegraphics[width=\singlefiguresize]{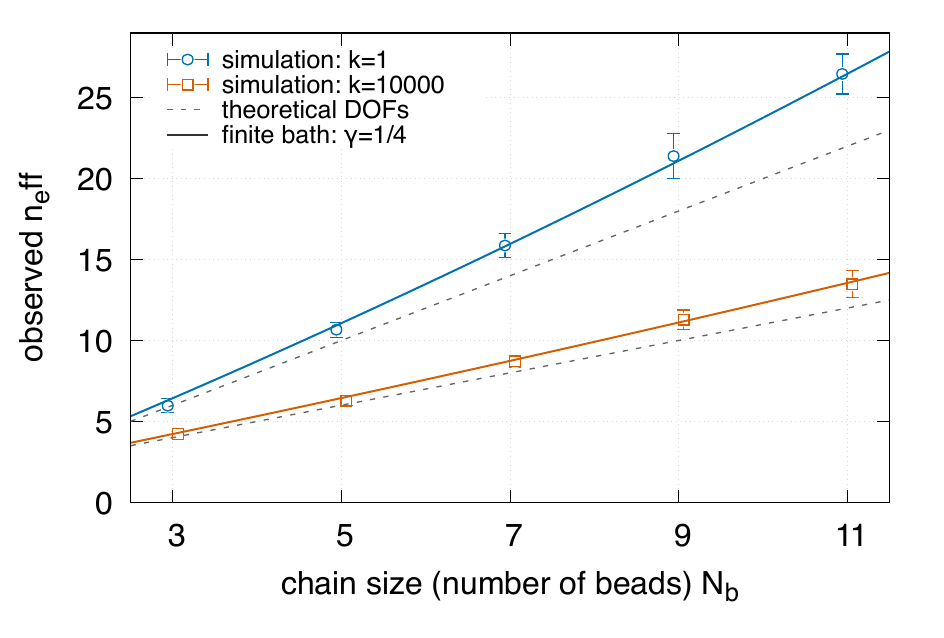}
\end{center}
\caption{Observed effective kinetic DOFs versus chain size $N_b$.
Circles and squares show the moment estimate obtained from
Eq.~(\ref{eq:canonical-moment-degree-count}) for $k=1$ and
$10000$, respectively; error bars are 95\% CIs.  Dashed lines show the
theoretical values $2N_b$ and $N_b+1$.
Solid curves show the finite-bath estimates obtained from
Eq.~(\ref{eq:finite-bath-neff}) using
$n_{\mathrm{res}}^{\mathrm{eq}}=(N_b-1)+(2+\gamma)N_s$ and
$n_{\mathrm{res}}^{\mathrm{QE}}=(2+\gamma)N_s$, with $\gamma=1/4$.
For each condition, the first two raw moments are averaged
over $M=20$ independent trajectories sampled every 10 time units over
$1000\leq t\leq5000$.}
\label{fig:free-end-neff-size}
\end{figure}

To examine the chain-size dependence of the effective DOFs,
we evaluate $n_{\mathrm{eff}}$ from
Eq.~(\ref{eq:canonical-moment-degree-count}) using the first two raw
moments averaged over $M=20$ independent trajectories.
We performed simulations for $N_b=3,5,7,9$, and $11$ at $k=1$ and $10000$,
as shown in Fig.~\ref{fig:free-end-neff-size}, together with the dashed
canonical-limit predictions and the solid finite-bath predictions.


For the finite-bath corrections in Eq.~(\ref{eq:finite-bath-neff}),
we write the solvent and interaction DOFs as
\begin{equation}
  \nsol=(2+\gamma)N_s,
  \label{eq:solvent-effective-dofs}
\end{equation}
where $\gamma$ represents the effective quadratic contribution of the
nonharmonic molecule--solvent interaction.
We use $\gamma=1/4$ throughout, following
Ref.~\cite{yanagita-konishi-pre-2021}.
For the flexible chain, the complementary
reservoir also contains the $N_b-1$ spring-potential DOFs, giving
$n_{\mathrm{res}}^{\mathrm{eq}}=(N_b-1)+\nsol$.  In the stiff
QE state, the stretching kinetic and potential modes are
frozen and the active complement is the solvent alone,
$n_{\mathrm{res}}^{\mathrm{QE}}=\nsol$.
The corresponding total DOFs are
\begin{equation*}
 n_{\mathrm{sys}}^{\mathrm{eq}}
 =n_{\mathrm{mol}}^{\mathrm{eq}}+n_{\mathrm{res}}^{\mathrm{eq}},
 \qquad
 n_{\mathrm{sys}}^{\mathrm{QE}}
 =n_{\mathrm{mol}}^{\mathrm{QE}}+n_{\mathrm{res}}^{\mathrm{QE}}.
\end{equation*}

Substituting these reservoir DOFs, together with
$n_{\mathrm{mol}}^{\mathrm{eq}}=2N_b$ and
$n_{\mathrm{mol}}^{\mathrm{QE}}=N_b+1$, into
Eq.~(\ref{eq:finite-bath-neff}) gives the solid curves in
Fig.~\ref{fig:free-end-neff-size}.  The dashed lines are the corresponding
canonical-limit values.
The observed $n_{\mathrm{eff}}$ increases overall with $N_b$, while the
$k=10000$ values remain below the corresponding $k=1$ values at every
size.  
The finite-bath predictions are in good agreement with the numerical results.


\begin{figure*}[!t]
\begin{center}
\includegraphics[width=0.90\textwidth]{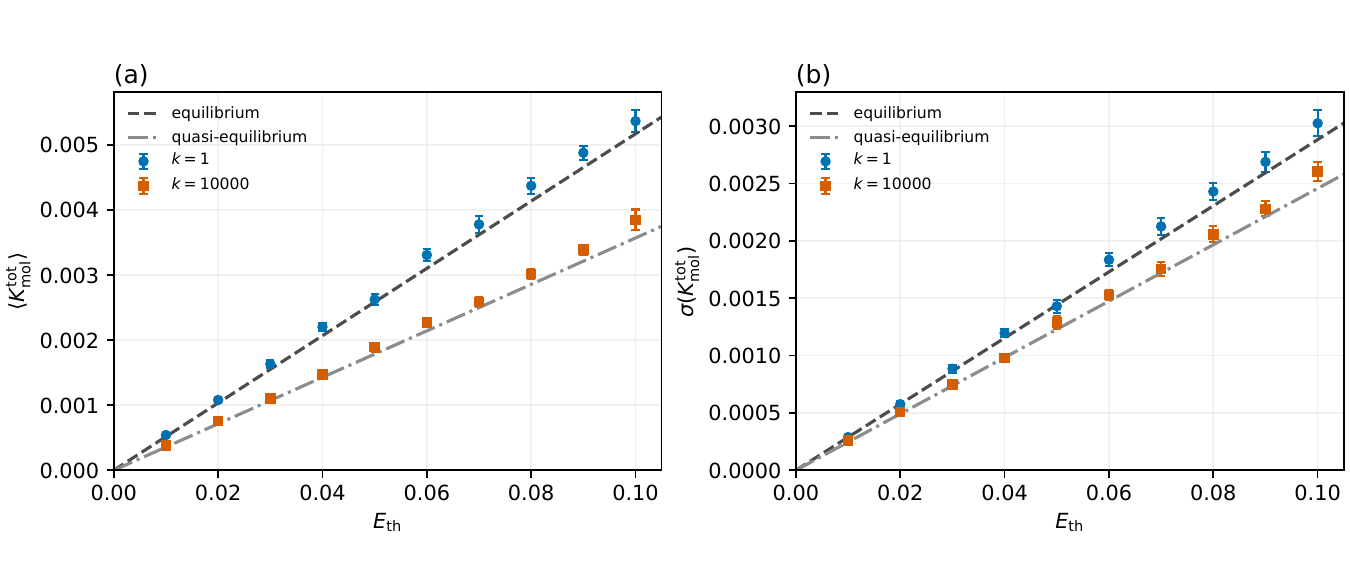}
\end{center}
\caption{Molecular kinetic-energy moments for $N_b=3$ versus the thermal
energy $E_{\mathrm{th}}$: (a) mean and (b) standard deviation.
In these simulations the molecule starts at rest with zero spring energy,
and the initial thermal energy is supplied entirely by the solvent:
$K_{\mathrm{mol}}^{\mathrm{ini,tot}}=V_{\mathrm{mol}}^{\mathrm{ini}}=0$
and $K_{\mathrm{sol}}^{\mathrm{ini,tot}}=E_{\mathrm{th}}$.
Open circles and squares show simulations for $k=1$ and $10000$, respectively;
bars are 95\% CIs.  Dashed and dash-dotted lines
are the equilibrium and QE predictions in
Eqs.~(\ref{eq:mean-initial-energy-lines}) and
(\ref{eq:std-initial-energy-lines}) with $\gamma=1/4$.  Each point uses
$M=20$ independent trajectories over $1000\leq t\leq5000$, sampled every
10 time units.}
\label{fig:mean-variance-combined}
\end{figure*}

The initial-energy dependence in Fig.~\ref{fig:mean-variance-combined} shows
whether the same reduced-degree picture also predicts the partition of the
mean energy and its fluctuation.  For these calculations, the molecule starts
at rest with zero spring energy.  The initially assigned thermal energy is
therefore entirely the solvent kinetic energy,
\begin{equation*}
 E_{\mathrm{th}}=K_{\mathrm{sol}}^{\mathrm{ini,tot}}.
\end{equation*}

With $E=E_{\mathrm{th}}$, substituting the equilibrium and QE DOF
counts into the finite-bath mean and variance in
Eq.~(\ref{eq:finite-bath-moments}) gives the theoretical mean lines in
panel (a):
\begin{equation}
 \begin{aligned}
 \left\langle K_{\mathrm{mol}}^{\mathrm{tot}}\right\rangle_{\rm eq}
   &=\frac{n_{\mathrm{mol}}^{\mathrm{eq}}}{n_{\mathrm{sys}}^{\mathrm{eq}}}
     E_{\mathrm{th}},\\
 \left\langle K_{\mathrm{mol}}^{\mathrm{tot}}\right\rangle_{\rm QE}
   &=\frac{n_{\mathrm{mol}}^{\mathrm{QE}}}{n_{\mathrm{sys}}^{\mathrm{QE}}}
     E_{\mathrm{th}},
 \end{aligned}
 \label{eq:mean-initial-energy-lines}
\end{equation}

The corresponding standard-deviation lines in panel (b) are
\begin{equation}
 \begin{aligned}
 \sigma_{\rm eq}(K_{\mathrm{mol}}^{\mathrm{tot}})
   &=\frac{\sqrt{2n_{\mathrm{mol}}^{\mathrm{eq}}
   n_{\mathrm{res}}^{\mathrm{eq}}}}
   {n_{\mathrm{sys}}^{\mathrm{eq}}
   \sqrt{n_{\mathrm{sys}}^{\mathrm{eq}}+2}}
   E_{\mathrm{th}},\\
 \sigma_{\rm QE}(K_{\mathrm{mol}}^{\mathrm{tot}})
   &=\frac{\sqrt{2n_{\mathrm{mol}}^{\mathrm{QE}}
   n_{\mathrm{res}}^{\mathrm{QE}}}}
   {n_{\mathrm{sys}}^{\mathrm{QE}}
   \sqrt{n_{\mathrm{sys}}^{\mathrm{QE}}+2}}
   E_{\mathrm{th}}.
 \end{aligned}
 \label{eq:std-initial-energy-lines}
\end{equation}
  Thus,
Eqs.~(\ref{eq:mean-initial-energy-lines}) and
(\ref{eq:std-initial-energy-lines}) follow directly from the finite-bath
moments in Eq.~(\ref{eq:finite-bath-moments}); their canonical forms are
recovered in the infinite-reservoir limit.  For both $k=1$ and
$10000$, the simulated
mean and standard deviation follow the corresponding equilibrium and
reduced-QE predictions qualitatively.

Figure~\ref{fig:free-nc5-kc-comparison} shows that the stiff-chain
molecular kinetic-energy distribution is broader than the flexible-chain
distribution, while Fig.~\ref{fig:free-end-neff-size} shows the corresponding
reduction in the moment-based effective DOF count.

\subsection{Dynamically induced conformations under normal-mode excitation}
\label{subsec:existing-excited-cases}

A dynamically induced conformation (DIC) is associated with a local minimum
of an effective potential generated by fast internal oscillations
\cite{yamaguchi-dic-2022}.  Its mode-selective stabilization was subsequently
extended to many-body chainlike bead--spring models
\cite{yamaguchi-dic-manybody-2023}, and the same vibrational-stabilization
mechanism was applied to a transition state in a three-body Lennard--Jones
system \cite{yamaguchi-dic-transition-2025}.  Its conformation and
energy-transfer properties can depend on both the initially excited normal
mode and its energy.

The QE and DIC states differ in their initial conditions and in how
energy is distributed among the molecular degrees of freedom.  The QE state
arises without selective excitation of an internal mode and is described by a
thermal distribution with reduced molecular kinetic DOFs.  In contrast, the
DIC case considered here is prepared by selectively exciting the lowest
longitudinal mode (mode 1) of a straight chain.  Under the strong time-scale
separation $k\gg1$, energy remains localized in this mode.  Although the
Hamiltonian in Eqs.~(\ref{eq:hamiltonian-all})--(\ref{eq:hamiltonian-interaction}) contains
no explicit bending potential, the fast internal oscillation generates an
effective potential that stabilizes the straight conformation
\cite{yamaguchi-dic-2022,yamaguchi-dic-manybody-2023}, and the molecule
undergoes bending fluctuations about this state.  The DIC molecular
kinetic-energy distribution therefore contains a coherent contribution from
the fast internal oscillation in addition to the thermal background and is
described by their convolution,
whereas the QE distribution retains a Maxwell--Boltzmann form with reduced
DOFs.

\begin{figure}[!t]
\begin{center}
\includegraphics[width=\singlefiguresize]{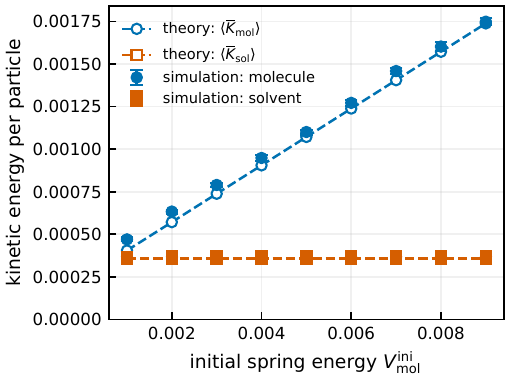}
\end{center}
\vspace{-5mm}
\caption{Mean kinetic energies per molecular bead and per solvent particle
versus the initial lowest-mode spring energy
$V_{\mathrm{mol}}^{\mathrm{ini}}$ for $N_b=3$, $k=1000$, and
$K_{\mathrm{sol}}^{\mathrm{ini,tot}}=0.020$, with
$K_{\mathrm{mol}}^{\mathrm{ini,tot}}=0$.  Filled symbols are means over
independent trajectories, bars are 95\% CIs, and
dashed curves with open symbols show
Eq.~(\ref{eq:dic-initial-deformation-response}) for $\gamma=1/4$.
The theoretical curves use $n_{\mathrm{mol}}^{\mathrm{DIC}}=N_b+1$.
Ensemble size and sampling are as in
Fig.~\ref{fig:free-nc5-kc-comparison}.}
\label{fig:dic-mean-energy}
\end{figure}

In Fig.~\ref{fig:dic-mean-energy}, a straight chain with $N_b=3$
is initialized with its spring energy entirely in the lowest longitudinal
normal mode.  The initial molecular kinetic energy is fixed at
$K_{\mathrm{mol}}^{\mathrm{ini,tot}}=0$, the solvent is assigned
$K_{\mathrm{sol}}^{\mathrm{ini,tot}}=0.020$,
and the initial spring energy $V_{\mathrm{mol}}^{\mathrm{ini}}$ is increased from 0.001 to 0.009.
The molecular-bead mean kinetic energy grows approximately linearly, whereas
the solvent-particle mean remains nearly constant.  This behavior
reflects the strong time-scale separation, which prevents most of the
vibrational energy initially assigned to the molecule from being transferred
to the solvent.

This DIC construction is distinct from the ordinary QE state discussed above.
For the thermal background of the DIC state, energy exchange with
the $N_b-1$ longitudinal stretching modes is strongly suppressed by the
separation of time scales.  These modes are therefore excluded from the
thermal kinetic count, while the coherent contribution of the initially
excited mode is treated separately.  The remaining molecular kinetic DOFs are
\begin{equation}
 n_{\mathrm{mol}}^{\mathrm{DIC}}
 =2N_b-(N_b-1)=N_b+1.
 \label{eq:dic-thermal-count}
\end{equation}
Here $n_{\mathrm{mol}}^{\mathrm{DIC}}$ is the number of active molecular
quadratic kinetic terms entering the thermal distribution.  The
potential-of-mean-force analysis in
Appendix~\ref{app:bending-effective-dimension} characterizes the bending
fluctuations.

Including the solvent and effective molecule--solvent interaction, the total
active thermal DOFs are
\begin{equation}
 \begin{aligned}
 n_{\mathrm{res}}^{\mathrm{DIC}}&=\nsol=(2+\gamma)N_s,\\
 n_{\mathrm{sys}}^{\mathrm{DIC}}
 &=n_{\mathrm{mol}}^{\mathrm{DIC}}+n_{\mathrm{res}}^{\mathrm{DIC}}.
 \end{aligned}
 \label{eq:dic-total-count}
\end{equation}
Within the two-component approximation, and neglecting the small
remaining potential-energy contributions, we write
$E_0\simeq E_{\mathrm{coh}}+E_{\mathrm{th}}$.
Here $E_{\mathrm{coh}}$ is the energy remaining in the initially excited
lowest mode, and $E_{\mathrm{th}}$ is the energy available for statistical
sharing among the active thermal DOFs.
Writing
$K_{\mathrm{mol}}^{\mathrm{tot}}=K_{\mathrm{mol}}^{\mathrm{coh}}
+K_{\mathrm{mol}}^{\mathrm{th}}$, the thermal energy is partitioned as
follows.  Under the quadratic thermal approximation, each of the
$n_{\mathrm{sys}}^{\mathrm{DIC}}$ active thermal DOFs carries a mean energy
$E_{\mathrm{th}}/n_{\mathrm{sys}}^{\mathrm{DIC}}$.  Summing this contribution
over the $n_{\mathrm{mol}}^{\mathrm{DIC}}$ active molecular kinetic DOFs gives
the first expression below, whereas the two translational DOFs of one solvent
particle give the second:
\begin{equation}
 \left\langle K_{\mathrm{mol}}^{\mathrm{th}}\right\rangle
 =\frac{n_{\mathrm{mol}}^{\mathrm{DIC}}}
 {n_{\mathrm{sys}}^{\mathrm{DIC}}}E_{\mathrm{th}},
 \qquad
 \left\langle\overline{K}_{\mathrm{sol}}\right\rangle
 =\frac{2}{n_{\mathrm{sys}}^{\mathrm{DIC}}}E_{\mathrm{th}}.
 \label{eq:dic-thermal-means}
\end{equation}
This is the same active-degree equipartition argument used in
Ref.~\cite{yanagita-konishi-pre-2021}, applied here to the thermal energy
$E_{\mathrm{th}}$ after separating the coherent contribution
$E_{\mathrm{coh}}$.
The coherent contribution is treated separately.  For an approximately
harmonic coherent mode, its kinetic part oscillates between zero and
$E_{\mathrm{coh}}$ and has mean $E_{\mathrm{coh}}/2$, as derived below.
The resulting mean-energy trends are
\begin{equation}
 \begin{aligned}
 \left\langle\overline{K}_{\mathrm{mol}}\right\rangle
 &=\frac{E_{\mathrm{coh}}}{2N_b}
   +\frac{n_{\mathrm{mol}}^{\mathrm{DIC}}}
   {N_b n_{\mathrm{sys}}^{\mathrm{DIC}}}E_{\mathrm{th}},\\
 \left\langle\overline{K}_{\mathrm{sol}}\right\rangle
 &=\frac{2}{n_{\mathrm{sys}}^{\mathrm{DIC}}}E_{\mathrm{th}}.
 \end{aligned}
 \label{eq:dic-initial-deformation-response}
\end{equation}
Using $E_{\mathrm{coh}}\simeq V_{\mathrm{mol}}^{\mathrm{ini}}$ and
$E_{\mathrm{th}}\simeq K_{\mathrm{sol}}^{\mathrm{ini,tot}}$,
Eq.~(\ref{eq:dic-initial-deformation-response}) gives the theoretical
molecular and solvent mean-energy responses shown in
Fig.~\ref{fig:dic-mean-energy}.  The simulated trends are qualitatively
consistent with these predictions.  In particular, the molecular energy
increases approximately with the theoretical slope $1/(2N_b)$, whereas the
solvent energy changes only weakly.  If the added deformation energy simply
thermalized throughout the system, the solvent kinetic energy would increase
on the same scale as the molecular mean kinetic energy.

\begin{figure*}[!t]
\begin{center}
\includegraphics[width=0.90\textwidth]{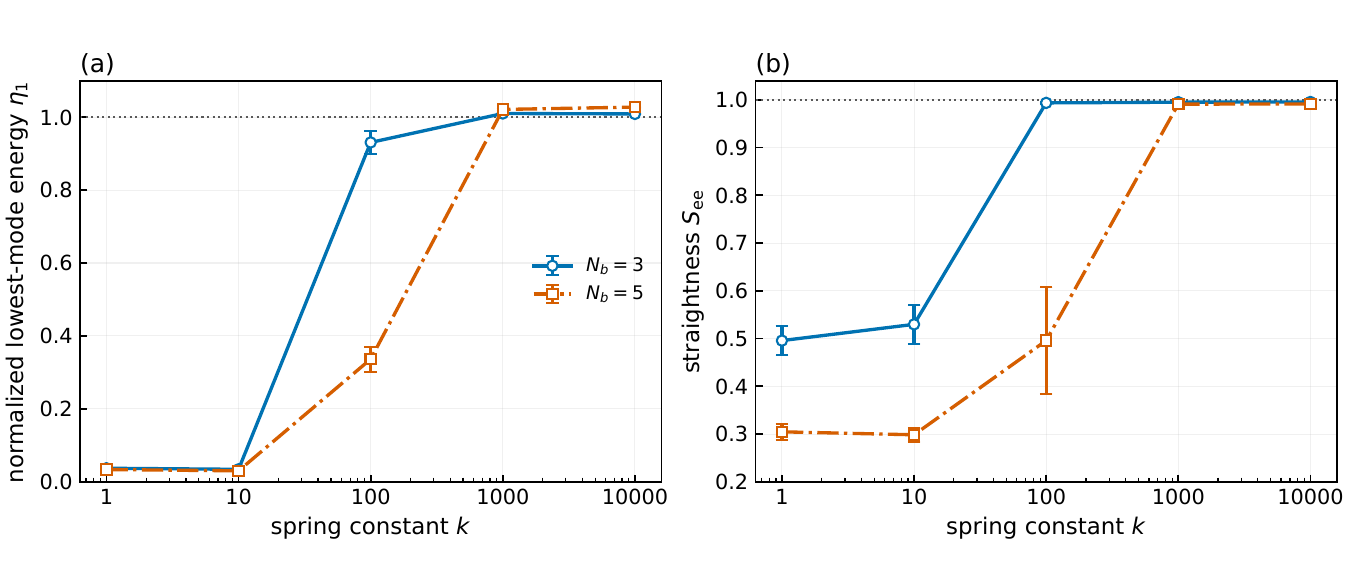}
\end{center}
\caption{Spring-stiffness dependence of (a) the normalized lowest-mode energy
$\eta_1$ and (b) the time-averaged end-to-end straightness $S_{\rm ee}$ defined in
Eq.~(\ref{eq:dic-mode-energy-straightness}), for $N_b=3$ and 5.
Each trajectory is averaged over $9000\leq t\leq10000$; open circles and
squares show means over $M=40$ independent trajectories for $N_b=3$ and 5,
respectively, and bars are 95\% CIs.  The
DIC simulations use $V_{\rm mol}^{\rm ini}=0.050$,
$K_{\rm sol}^{\rm ini,tot}=0.050$, and
$K_{\rm mol}^{\rm ini,tot}=0$.  Horizontal dotted lines mark $\eta_1=1$ and
the straight-chain reference, respectively.}
\label{fig:dic-mode-energy-straightness}
\end{figure*}

The nearly constant solvent energy in
Fig.~\ref{fig:dic-mean-energy} is an indirect signature of suppressed
energy transfer from the initially excited molecular vibration.  We examine
this interpretation more directly by following the energy $E_1(t)$ of the
initially excited lowest longitudinal mode.  At $t=0$, the straight
chain is deformed along this mode so that
$E_1(0)=V_{\rm mol}^{\rm ini}=0.050$.  All molecular beads start at rest,
as in Eq.~(\ref{eq:dic-initial-rest}); the solvent carries the initial
kinetic energy $K_{\rm sol}^{\rm ini,tot}=0.050$.
The instantaneous longitudinal-mode energy $E_1(t)$ is defined in
Appendix~\ref{app:longitudinal-mode-energy}.
Figure~\ref{fig:dic-mode-energy-straightness} shows the normalized lowest-mode
energy and molecular straightness averaged over
$9000\leq t\leq10000$.  We define
\begin{equation}
 \eta_1=\left\langle\frac{E_1(t)}{E_1(0)}\right\rangle_t,
 \qquad
 S_{\rm ee}=\left\langle
 \frac{R_{\rm ee}(t)}{(N_b-1)\ell}
 \right\rangle_t,
 \label{eq:dic-mode-energy-straightness}
\end{equation}
where $R_{\rm ee}(t)=|\VEC{r}_{N_b}(t)-\VEC{r}_1(t)|$.
Here $\langle\cdot\rangle_t$ denotes a time average
over $9000\leq t\leq10000$.
Here, $\eta_1$ is the normalized energy of the initially excited lowest
mode, whereas $S_{\rm ee}$ is the normalized end-to-end distance.  Thus,
$\eta_1=1$ means that the time average of the lowest-mode
energy equals its initial value, and $S_{\rm ee}=1$ corresponds to a straight
chain with equilibrium bond lengths.

For both chain sizes, as $k$ increases, $\eta_1$ rises from small
values toward unity [Fig.~\ref{fig:dic-mode-energy-straightness}(a)]
and $S_{\rm ee}$ approaches the straight-chain limit
[Fig.~\ref{fig:dic-mode-energy-straightness}(b)].  These correlated changes show that increasing the fast--slow
time-scale separation suppresses lowest-mode energy transport and
stabilizes a straighter conformation.  Together with the nearly unchanged
solvent energy in Fig.~\ref{fig:dic-mean-energy}, these correlated changes
provide the direct dynamical signature of DIC considered here.

We now show the construction of the DIC convolution.  In the
harmonic-mode approximation, the instantaneous kinetic energy is
\begin{equation}
 K_{\mathrm{mol}}^{\mathrm{coh}}(t)
 =E_{\mathrm{coh}}\sin^2(\omega_1 t+\varphi_0),
 \qquad
 \left\langle K_{\mathrm{mol}}^{\mathrm{coh}}\right\rangle
 =\frac{E_{\mathrm{coh}}}{2}.
 \label{eq:dic-coherent-kinetic}
\end{equation}
Here $\omega_1$ is the angular frequency of mode 1 in the harmonic
approximation, and $\varphi_0$ is its initial phase.
Thus ``one half of the deformation energy'' refers to the phase average, not
to a kinetic energy fixed at $E_{\mathrm{coh}}/2$.  For the
distribution comparison below, we use the initial mode energy as the
leading-order approximation to the coherent energy and set
$E_{\mathrm{coh}}=E_1(0)=V_{\mathrm{mol}}^{\mathrm{ini}}=0.050$ and
$E_{\mathrm{th}}=K_{\mathrm{sol}}^{\mathrm{ini,tot}}=0.050$.

Uniform sampling of the phase therefore gives the normalized
arcsine density of $K_{\mathrm{mol}}^{\mathrm{coh}}$:
\begin{equation}
 P_{\rm coh}(u)=
 \frac{1}{\pi\sqrt{u(E_{\mathrm{coh}}-u)}},
 \qquad 0<u<E_{\mathrm{coh}}.
 \label{eq:dic-arcsine}
\end{equation}
For the DIC value $n_{\mathrm{mol}}^{\mathrm{DIC}}$, the independently
thermalized molecular contribution is
\begin{equation}
 \begin{aligned}
 P_{\rm th}(w)&=
 \frac{1}{Z_{\rm th}(\beta_{\rm th})}
 w^{\alpha-1}e^{-\beta_{\rm th}w},\\
 Z_{\rm th}(\beta_{\rm th})&=
 \int_0^\infty w^{\alpha-1}e^{-\beta_{\rm th}w}\,dw,\\
 \alpha&=\frac{n_{\mathrm{mol}}^{\mathrm{DIC}}}{2},\\
 n_{\mathrm{sys}}^{\mathrm{DIC}}
 &=n_{\mathrm{mol}}^{\mathrm{DIC}}+\nsol,\\
 \left\langle K_{\mathrm{mol}}^{\mathrm{th}}\right\rangle
 &=E_{\mathrm{th}}
 \frac{n_{\mathrm{mol}}^{\mathrm{DIC}}}
 {n_{\mathrm{sys}}^{\mathrm{DIC}}},\\
 \beta_{\rm th}&=\frac{\alpha}
 {\left\langle K_{\mathrm{mol}}^{\mathrm{th}}\right\rangle}
 =\frac{n_{\mathrm{sys}}^{\mathrm{DIC}}}{2E_{\mathrm{th}}}.
 \end{aligned}
 \label{eq:dic-thermal-canonical}
\end{equation}
In the convolution model for the DIC distribution, the thermal background is
represented by this canonical reference distribution.
Assuming statistical independence of the coherent phase
and the thermal background, the density of
$K=K_{\mathrm{mol}}^{\mathrm{coh}}
+K_{\mathrm{mol}}^{\mathrm{th}}$ is the normalized convolution
\begin{equation}
 P_{\rm DIC}(K)
 =\int_{0}^{\min(K,E_{\mathrm{coh}})}
 P_{\rm th}(K-u)P_{\rm coh}(u)\,du.
 \label{eq:dic-convolution}
\end{equation}

Using $u(\theta)=E_{\mathrm{coh}}(1+\cos\theta)/2$ to
regularize the integrable endpoint singularities of the arcsine density,
Eq.~(\ref{eq:dic-convolution}) becomes
\begin{equation}
 P_{\rm DIC}(K)=\frac{1}{\pi}\int_0^\pi
 P_{\rm th}\!\left[K-\frac{E_{\mathrm{coh}}}{2}(1+\cos\theta)\right]d\theta,
 \label{eq:dic-convolution-theta}
\end{equation}
where $P_{\rm th}(w)=0$ for $w\leq0$.  We evaluate the convolution in
Eq.~(\ref{eq:dic-convolution-theta}) by determining $\beta_{\rm th}$ from the
thermal mean $\langle K_{\mathrm{mol}}^{\mathrm{th}}\rangle$ in
Eq.~(\ref{eq:dic-thermal-means}) through
$\beta_{\rm th}=\alpha/\langle K_{\mathrm{mol}}^{\mathrm{th}}\rangle$, as
defined in Eq.~(\ref{eq:dic-thermal-canonical}).

\begin{figure}[!t]
\centering
\includegraphics[width=0.90\columnwidth]{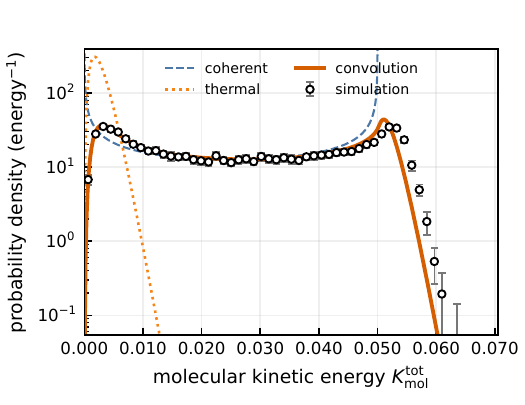}
\caption{Representative total molecular kinetic-energy distribution
in the DIC state for $N_b=5$ and $k=10000$.
The blue dashed and orange dotted curves show the coherent arcsine
density and the thermal canonical density, respectively.  The solid curve
shows their normalized convolution, Eq.~(\ref{eq:dic-convolution-theta}), with
$n_{\mathrm{mol}}^{\mathrm{DIC}}=N_b+1$,
$E_{\mathrm{coh}}=E_1(0)=V_{\mathrm{mol}}^{\mathrm{ini}}=0.050$, and
$E_{\mathrm{th}}=K_{\mathrm{sol}}^{\mathrm{ini,tot}}=0.050$.  Open circles
show the mean histogram density over 40 independent trajectories, and
bars are 95\% CIs.
The simulations use $K_{\mathrm{mol}}^{\mathrm{ini,tot}}=0$,
$V_{\mathrm{mol}}^{\mathrm{ini}}=0.050$, and
$K_{\mathrm{sol}}^{\mathrm{ini,tot}}=0.050$.
The data use the same $k=10000$ ensemble as
Fig.~\ref{fig:dic-mode-energy-straightness}, with $M=40$ independent
trajectories sampled every 10 time units over
$1000\leq t\leq5000$.}
\label{fig:dic-distributions}
\end{figure}

We examined the DIC total molecular kinetic-energy distributions
for $N_b=3,5,7$, and 9 at $k=10000$.  For every chain size, the molecule
starts as a straight chain with its spring energy
$V_{\mathrm{mol}}^{\mathrm{ini}}=0.050$ entirely in the lowest longitudinal
normal mode, $K_{\mathrm{mol}}^{\mathrm{ini,tot}}=0$, and
$K_{\mathrm{sol}}^{\mathrm{ini,tot}}=0.050$.  The corresponding DIC solvent
distributions, not shown, remain close to the exponential form already
shown in Fig.~\ref{fig:free-nc5-kc-comparison}.

For all four chain sizes, the molecular distribution is not
described by a single canonical kinetic-energy law.  Its broad two-component
structure is qualitatively captured by the convolution of a coherent
arcsine contribution and a thermal canonical contribution using
$n_{\mathrm{mol}}^{\mathrm{DIC}}=N_b+1$ from
Eq.~(\ref{eq:dic-thermal-count}).  In this leading-order
approximation, $E_{\mathrm{coh}}=E_1(0)=V_{\mathrm{mol}}^{\mathrm{ini}}=0.050$
and $E_{\mathrm{th}}=K_{\mathrm{sol}}^{\mathrm{ini,tot}}=0.050$ for every
chain size.  Figure~\ref{fig:dic-distributions} shows the
representative $N_b=5$ distribution; the distributions for $N_b=3,7$, and 9
are likewise qualitatively described by the same convolution.

\section{Summary}
\label{sec:summary}

We investigated the kinetic-energy distributions of a bead--spring
molecule in a two-dimensional solvent.  The results are classified
into (A) a flexible-chain regime and (B) a stiff-chain regime, with the latter
further divided into the QE and DIC states according to the initial
condition.

(A)  For flexible chains ($k=1$), the
total molecular kinetic energy has a distribution qualitatively consistent
with the Maxwell--Boltzmann form for the theoretical equilibrium DOFs
$n_{\mathrm{mol}}^{\mathrm{eq}}=2N_b$, while the observed effective
DOFs are shifted from their infinite-bath value.  The finite-bath
correction qualitatively accounts for this shift and its chain-size
dependence over $N_b=3,5,7,9$, and $11$, while
Appendix~\ref{app:finite-bath-solvent-size} shows that increasing the solvent
size drives the observed values toward the corresponding theoretical
canonical DOFs.  Thus, deviations of $n_{\mathrm{eff}}$ from
$n_{\mathrm{mol}}^{\mathrm{eq}}=2N_b$ need not be
attributed to incomplete equilibration of the flexible molecule.

(B)  For stiff chains
($k\gg1$), two distinct states arise depending on the
initial condition.  (B1) Stiff springs produce a QE state.  Because the stretching modes
exchange energy only weakly with the remaining DOFs, the total molecular
kinetic-energy distribution retains a Maxwell--Boltzmann form but broadens as
the active molecular kinetic DOFs are reduced.  The observed effective kinetic
DOFs approach the reduced theoretical value
$n_{\mathrm{mol}}^{\mathrm{QE}}=N_b+1$, and the mean and
standard deviation over the range of initial energies show good qualitative
agreement with the corresponding QE energy-partition predictions.  The
reduced theoretical thermal DOFs therefore provide a common interpretation
of both the distribution shape and energy sharing in the QE state.  This
conclusion is supported by the normalized distribution shapes,
the chain-size dependence, and the initial-energy dependence of the first two
moments.

(B2) Excitation of the lowest longitudinal mode produces a dynamically
induced conformation (DIC), with the molecule initially at rest and the
background kinetic energy assigned to the solvent.  As $k$ increases, the late-time lowest-mode
energy ratio $\eta_1$ approaches unity, and the normalized end-to-end
distance approaches the straight-chain value.  These correlated energetic and structural
changes demonstrate that stronger time-scale separation suppresses energy
transfer from the initially excited mode and stabilizes the DIC.

In this DIC regime, the solvent remains close to a thermal exponential
distribution, whereas the molecular kinetic energy is not described by a
single canonical law.  For $N_b=3,5,7$, and 9, its principal
structure is qualitatively captured by the convolution of a coherent arcsine
density and a thermal canonical density.  The convolution constructed from
the prescribed initial energies, using $E_{\mathrm{coh}}=E_1(0)$ for the coherent component and
$n_{\mathrm{mol}}^{\mathrm{DIC}}=N_b+1$ for the thermal component
qualitatively captures the broad two-component structure of the simulated
molecular distributions.

The results support the qualitative distinction between the reduced
theoretical DOFs in the QE state and the persistence of energy
in the initially excited lowest mode in DIC.

\appendix
\section{Solvent-size convergence toward the canonical limit}
\label{app:finite-bath-solvent-size}

The finite-bath interpretation in Sec.~\ref{sec:reference-distributions}
can be tested directly by increasing the number of solvent particles while
holding the molecular subsystem fixed.  We therefore performed additional
simulations of the solvent-size dependence for $N_b=5$ with
$N_s=24,48,96,192$, and 384 at $k=1$ and $10000$.  To compare baths at the same
macroscopic state, we use the main-text condition as the reference,
$N_s^{\rm ref}=48$, $L_{\rm wall}^{\rm ref}=4.5$, and
$K_{\rm sol,ref}^{\rm ini,tot}=0.1$.  The wall size and initial solvent
kinetic energy were scaled as
\begin{equation}
 \begin{aligned}
 L_{\rm wall}(N_s)
 &=L_{\rm wall}^{\rm ref}
 \sqrt{\frac{N_s}{N_s^{\rm ref}}},\\
 K_{\rm sol}^{\rm ini,tot}(N_s)
 &=K_{\rm sol,ref}^{\rm ini,tot}
 \frac{N_s}{N_s^{\rm ref}}.
 \end{aligned}
 \label{eq:appendix-solvent-size-scaling}
\end{equation}
so that the solvent areal density and initial kinetic energy per solvent
particle remain fixed.  The molecule was initialized diagonally with zero
kinetic and spring energy.  For every pair $(N_s,k)$, 20 independently
initialized trajectories were sampled over $1000\leq t\leq5000$ at intervals
of 10.

\begin{figure*}[!t]
\begin{center}
\includegraphics[width=0.92\textwidth]{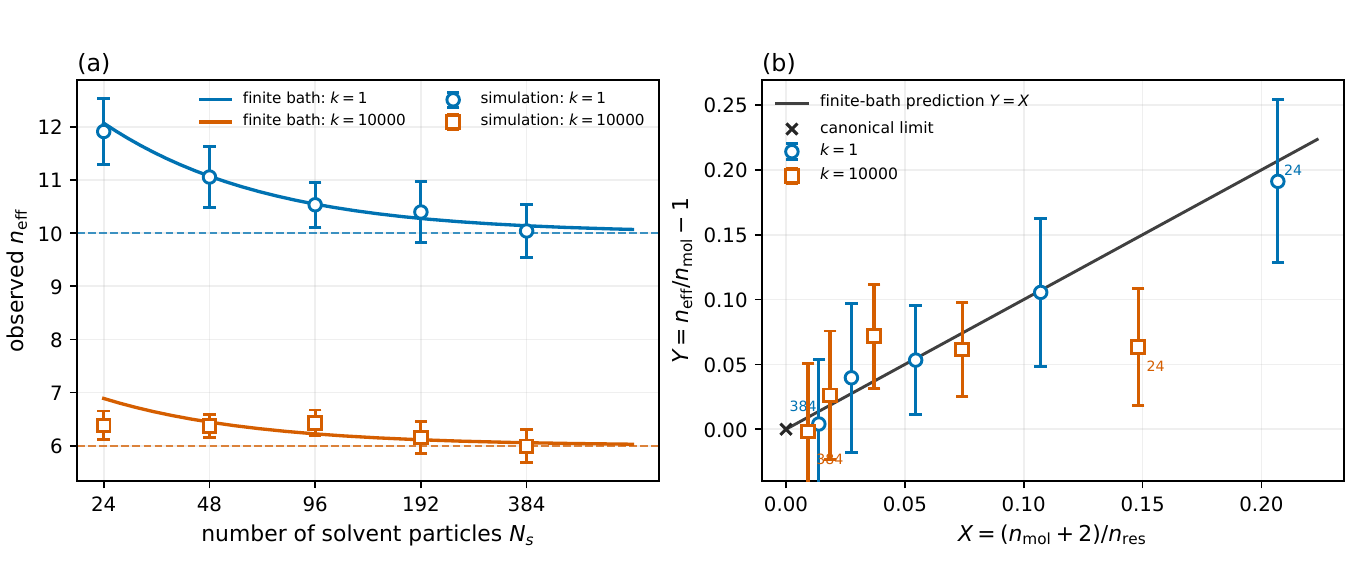}
\end{center}
\caption{Convergence of the observed effective molecular kinetic DOFs with solvent
size for $N_b=5$.  (a) Symbols show the simulations, solid curves show the
finite-bath predictions, and dashed lines show the corresponding equilibrium
and QE canonical limits.  (b) The same results in terms of
$X=(\nmol+2)/\nres$ and
$Y=n_{\mathrm{eff}}/\nmol-1$; the finite-bath prediction is
$Y=X$.  Error bars are 95\% CIs.}
\label{fig:appendix-finite-bath-neff}
\end{figure*}

For the flexible chain,
\begin{equation}
 n_{\mathrm{mol}}^{\mathrm{eq}}=2N_b,\qquad
 n_{\mathrm{res}}^{\mathrm{eq}}
 =(N_b-1)+(2+\gamma)N_s,
 \label{eq:appendix-solvent-size-count-eq}
\end{equation}
whereas the reduced theoretical QE DOFs for the stiff chain are
\begin{equation}
 n_{\mathrm{mol}}^{\mathrm{QE}}=N_b+1,\qquad
 n_{\mathrm{res}}^{\mathrm{QE}}=(2+\gamma)N_s.
 \label{eq:appendix-solvent-size-count-qe}
\end{equation}
For the present simulations with $N_b=5$, the corresponding
canonical-limit values are $n_{\mathrm{mol}}^{\mathrm{eq}}=10$ and
$n_{\mathrm{mol}}^{\mathrm{QE}}=6$.  As $N_s$ increases,
$\nres$ grows in proportion to $N_s$, the finite-bath correction
in Eq.~(\ref{eq:finite-bath-neff}) vanishes, and $n_{\mathrm{eff}}$
approaches these respective values.

For this solvent-size analysis, we set $\gamma=1/4$, following
Ref.~\cite{yanagita-konishi-pre-2021}.
Substitution of Eqs.~(\ref{eq:appendix-solvent-size-count-eq}) and
(\ref{eq:appendix-solvent-size-count-qe}) into
Eq.~(\ref{eq:finite-bath-neff}) gives the curves in
Fig.~\ref{fig:appendix-finite-bath-neff}.

For $k=1$, the observed effective DOFs decrease monotonically toward
$n_{\mathrm{mol}}^{\mathrm{eq}}=10$ as the solvent bath grows and follows
the finite-bath prediction qualitatively.  Thus the finite-bath excess
diminishes as the reservoir grows, and the largest bath is also consistent
with the canonical limit.

For $k=10000$, the corresponding values approach the reduced-DOF
canonical limit $n_{\mathrm{mol}}^{\mathrm{QE}}=6$, although the smallest
bath shows a visible departure from the ideal quadratic-reservoir estimate.
Together, the flexible- and stiff-chain results show directly
that the upward shift of the observed effective DOFs is a
finite-reservoir effect and vanishes toward the appropriate theoretical
molecular DOFs in the canonical limit as the solvent becomes large.

As an auxiliary comparison for the $N_b=5$ ensembles in
Fig.~\ref{fig:free-nc5-kc-comparison}, we estimate the solvent and molecular
inverse temperatures from the unscaled kinetic-energy means:
\begin{equation}
 \beta_{\mathrm{sol}}=\frac{1}{\langle\overline{K}_{\mathrm{sol}}\rangle},\qquad
 \beta_{\mathrm{mol}}=\frac{\nmol}
 {2\langle K_{\mathrm{mol}}^{\mathrm{tot}}\rangle}.
 \label{eq:subsystem-beta-estimates}
\end{equation}
Using $\nmol=10$ at $k=1$ and $\nmol=6$ at $k=10000$,
we obtain $(\beta_{\mathrm{sol}},\beta_{\mathrm{mol}})\simeq(591,583)$ and
$(550,558)$, respectively.  Within each state, the two estimates are close.

\section{Bending potentials of mean force}
\label{app:bending-effective-dimension}

This Appendix characterizes the bending fluctuations in the DIC
state.  The analysis uses additional
simulations with $k=10000$,
$V_{\rm mol}^{\rm ini}=0.050$,
$K_{\rm sol}^{\rm ini,tot}=0.010$,
$K_{\rm mol}^{\rm ini,tot}=0$, $N_s=48$, and
$N_b=3,5,7$, and 9.  For each chain size, 20 independent trajectories were
analyzed over $1000\leq t\leq5000$.

Let
\begin{equation}
 \VEC{b}_i=\VEC{r}_{i+1}-\VEC{r}_i,
 \qquad \widehat{\VEC{b}}_i=\frac{\VEC{b}_i}{|\VEC{b}_i|}.
\end{equation}
The signed local bending angles are
\begin{equation}
 \begin{aligned}
 \theta_i&=\operatorname{Arg}\!\left[
 \widehat{\VEC{b}}_i\mathbin{\cdot}\widehat{\VEC{b}}_{i+1}
 +\iu
 (\widehat{\VEC{b}}_i\mathbin{\times}
  \widehat{\VEC{b}}_{i+1})_z\right],\\
 &\hspace{4em}-\pi<\theta_i\leq\pi,
 \qquad i=1,\ldots,N_b-2.
 \end{aligned}
 \label{eq:appendix-bending-angle}
\end{equation}
Here $\iu^2=-1$, and $\operatorname{Arg}$ denotes the principal
argument.  This definition assigns the sign through the orientation of two
successive bond vectors.
We write these angles as the vector $\bm{\theta}$ and form their covariance
matrix
\begin{equation}
 C=\left\langle
 (\bm{\theta}-\langle\bm{\theta}\rangle)
 (\bm{\theta}-\langle\bm{\theta}\rangle)^{\mathsf T}
 \right\rangle.
 \label{eq:appendix-bending-covariance}
\end{equation}

Here $\langle\cdot\rangle$ denotes an average over all samples
collected from the 20 trajectories for a given chain size over
$1000\leq t\leq5000$. We estimate $C$ using the sample covariance.
Let $\VEC{e}_p$ be orthonormal eigenvectors of $C$ with eigenvalues
$\lambda_p$, so that $C\VEC{e}_p=\lambda_p\VEC{e}_p$ and
$\VEC{e}_p^{\mathsf T}\VEC{e}_q=\delta_{pq}$.
The standardized covariance coordinate is then
\begin{equation}
 z_p=\frac{\VEC{e}_p^{\mathsf T}
 (\bm{\theta}-\langle\bm{\theta}\rangle)}{\sqrt{\lambda_p}}.
 \label{eq:appendix-bending-coordinate}
\end{equation}
The vectors $\VEC{e}_p$ define statistical covariance modes of the bending
angles; they are not the mechanical normal modes used to prepare the initial
DIC state.

\begin{figure}[!t]
\begin{center}
\includegraphics[width=\singlefiguresize]{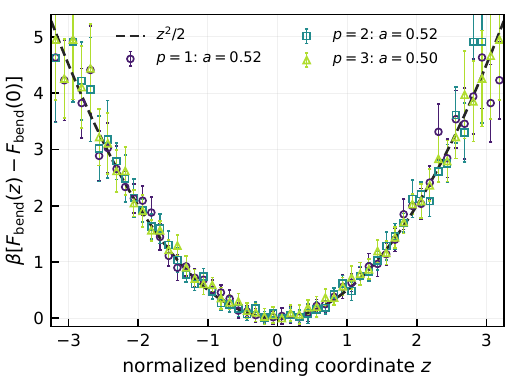}
\end{center}
\caption{Potentials of mean force for the three standardized bending
covariance coordinates of the $N_b=5$ DIC chain.  Symbols show the simulation
results with 95\% CIs from 20 independent trajectories.  The dashed curve is
the harmonic reference $x^2/2$; the legend gives the fitted coefficient $a$
defined by $\beta[F_p(x)-F_p(0)]\simeq a x^2$ over $|x|\leq2$.}
\label{fig:appendix-bending-pmf}
\end{figure}

Let $P_p(x)$ denote the marginal probability density of the standardized
covariance coordinate $z_p$.  The potential of mean force is defined, up to
an additive constant, by
\begin{equation}
 \beta\left[F_p(x)-F_p(0)\right]
 =-\ln\!\left[\frac{P_p(x)}{P_p(0)}\right].
 \label{eq:appendix-bending-pmf}
\end{equation}
Across the chain sizes analyzed, the central parts of all $N_b-2$ covariance
modes are close to the harmonic form $x^2/2$.  Quadratic fits over
$|x|\leq2$ give coefficients $0.48$--$0.52$ and coefficients of determination
$0.98$--$0.99$.  Figure~\ref{fig:appendix-bending-pmf} shows the three modes
for $N_b=5$ as a representative example.
The corresponding potentials of mean force are therefore
approximately harmonic in the standardized covariance coordinates.

\section{Definition of the instantaneous longitudinal-mode energy}
\label{app:longitudinal-mode-energy}

This Appendix defines the instantaneous longitudinal-mode energy used in
Fig.~\ref{fig:dic-mode-energy-straightness}.  For each bond, let
\begin{equation}
 \begin{aligned}
 \VEC{b}_i&=\VEC{r}_{i+1}-\VEC{r}_i,\qquad
 \widehat{\VEC{b}}_i=\frac{\VEC{b}_i}{|\VEC{b}_i|},\\
 \xi_i&=|\VEC{b}_i|-\ell,
 \qquad i=1,\ldots,N_b-1.
 \end{aligned}
 \label{eq:appendix-mode-bond-extension}
\end{equation}
The bond-extension rates are
\begin{equation}
 \dot{\xi}_i=
 \widehat{\VEC{b}}_i\mathbin{\cdot}
 (\VEC{v}_{i+1}-\VEC{v}_i),
 \qquad \VEC{v}_i=\frac{\VEC{p}_i}{m}.
 \label{eq:appendix-mode-bond-rate}
\end{equation}
We collect these quantities into the vectors $\bm{\xi}$ and
$\dot{\bm{\xi}}$.

For the equal-mass free-end chain, define the symmetric
$(N_b-1)\times(N_b-1)$ matrix $G(t)$ by
\begin{equation}
 \begin{aligned}
 G_{ii}&=2,\\
 G_{i,i+1}=G_{i+1,i}
 &=-\widehat{\VEC{b}}_i\mathbin{\cdot}\widehat{\VEC{b}}_{i+1},
 \end{aligned}
 \label{eq:appendix-mode-bond-matrix}
\end{equation}
with all other entries zero.  Its instantaneous eigenvalues and orthonormal
eigenvectors satisfy
\begin{equation}
 \begin{aligned}
 G\VEC{e}_p&=\lambda_p\VEC{e}_p,\qquad
 \VEC{e}_p^{\mathsf T}\VEC{e}_q=\delta_{pq},\\
 0<\lambda_1&\leq\cdots\leq\lambda_{N_b-1}.
 \end{aligned}
 \label{eq:appendix-mode-eigenproblem}
\end{equation}
The corresponding instantaneous harmonic frequencies are
$\omega_p=\sqrt{k\lambda_p/m}$.

The harmonic energy assigned to mode $p$ is defined as
\begin{equation}
 \begin{aligned}
 E_p(t)
 &=\frac{m}{2\lambda_p(t)}
 \left[\VEC{e}_p(t)^{\mathsf T}\dot{\bm{\xi}}(t)\right]^2\\
 &\quad+\frac{k}{2}
 \left[\VEC{e}_p(t)^{\mathsf T}\bm{\xi}(t)\right]^2.
 \end{aligned}
 \label{eq:appendix-instantaneous-mode-energy}
\end{equation}
The lowest-mode energy $E_1(t)$ in
Eq.~(\ref{eq:dic-mode-energy-straightness}) is obtained by setting $p=1$.
Both projections use the instantaneous eigenvector.  In particular, the
velocity projection is $\VEC{e}_p^{\mathsf T}\dot{\bm{\xi}}$, rather than the
time derivative of $\VEC{e}_p^{\mathsf T}\bm{\xi}$.
For the initial straight chain excited only in mode 1 with zero molecular
velocity, this definition gives
$E_1(0)=V_{\mathrm{mol}}^{\mathrm{ini}}$.

\acknowledgments
This work was supported by JSPS KAKENHI Grant Number JP24K06906.
One of the authors (T.K.) would like to thank Chubu University for financial support. 

OpenAI Codex assisted with manuscript organization and language
revision.  The authors directed this work, checked the revised manuscript,
and take full responsibility for the content of the article.

\section*{Data Availability}
There are no publicly available research data or software supporting this
manuscript. Requests for further information or data should be sent to the
authors.


\bibliography{refchain}

\end{document}